\documentclass{article} 
\usepackage{iclr2027_conference,times}

\usepackage{amsmath,amsfonts,bm}

\def\eqref#1{equation~\ref{#1}}

\def\1{\bm{1}}

\DeclareMathAlphabet{\mathsfit}{\encodingdefault}{\sfdefault}{m}{sl}
\SetMathAlphabet{\mathsfit}{bold}{\encodingdefault}{\sfdefault}{bx}{n}

\usepackage{hyperref}
\usepackage{url}
\usepackage{graphicx}
\usepackage{booktabs}
\usepackage{multirow}
\usepackage{wrapfig}
\usepackage{adjustbox}
\usepackage{xcolor}
\usepackage{placeins}

\newcommand{\revc}{black}
\DeclareRobustCommand{\rev}[1]{{\leavevmode\color{\revc}#1}}
\DeclareRobustCommand{\revcolor}{\color{\revc}}

\makeatletter
\providecommand{\captionof}[1]{\def\@captype{#1}\caption}
\makeatother

\title{PSWS: Learning Predictive Semantic World State for Multimodal Understanding}

\author{Chunlei Meng\textsuperscript{1}, Jacqueline J. Pang\textsuperscript{2}, Chih-Ting Liao\textsuperscript{3}, Pengbin Feng\textsuperscript{4}, Chun Ouyang\textsuperscript{1}\thanks{Corresponding Authors. \\ This Paper has been Accepted by ICLR 2027.},
Zhongxue Gan\textsuperscript{1}\footnotemark[1]\\
\textsuperscript{1}College of Intelligent Robotics and Advanced Manufacturing, Fudan University\\
\textsuperscript{2}Cornell University, \\
\textsuperscript{3}University of New South Wales,\\
\textsuperscript{4}University of Southern California\\
\texttt{clmeng23@m.fudan.edu.cn} \\
}

\iclrfinalcopy

\begin{document}
\maketitle

\begin{abstract}
Most multimodal understanding models optimize representations for recognizing the semantic label of the current observation. Such supervision, however, does not explicitly require the representation to preserve evidence that is predictive of subsequent semantic changes. We formalize this limitation as Semantic Transition Aliasing (STA): histories with the same current label but different next-label transitions may remain insufficiently separated in the learned state space. We propose Predictive Semantic World State (PSWS) model, a task-grounded and action-free predictive semantic-state model that infers a current state from past-only textual, acoustic, and visual observations and predicts its one-step evolution without accessing future observations at inference. PSWS factorizes current-semantic and transition-oriented evidence through dedicated latent queries, predicts modality- and interaction-specific state increments using an evidence-conditioned router, and aligns the predicted state with an EMA-encoded future target available only during training. A shared decoder grounds current and predicted states in the same label space. PSWS improves over reported current-recognition references and yields gains in future-label prediction and changed-transition performance under a unified causal protocol with supervision- and modality-matched baselines. \rev{Its future-prediction advantage persists when the strongest controlled baseline is trained with the same contrastive objective on transition signatures.} Additional analyses evaluate transition separation, routing behavior, statistical reliability, and computational cost.
\end{abstract}

\section{Introduction}
Multimodal understanding aims to infer task-relevant semantics from heterogeneous observations, including language, acoustic behavior, visual behavior, and their temporal interactions~\citep{misa,TSD,DEVA,Semi-IIN}. Most existing methods formulate this problem as current-state recognition, $\mathbf{X}_{\leq t}^{T,A,V} \longrightarrow \mathbf{z}_t \longrightarrow y_t$, where the learned representation is optimized to predict the current label~\citep{DLF,TSDA,GsiT}. Cross-modal attention, graph reasoning, representation disentanglement, contrastive learning, and adaptive fusion have substantially improved this paradigm~\citep{EMOE,CLCR}. Nevertheless, recognizing what the current observation expresses is not equivalent to modeling how the underlying semantic condition may evolve~\citep{PRMF,ALMT}. Two observations may share the same current label but contain different prosodic, visual, historical, or cross-modal cues that imply different next states~\citep{ROSA,CMAD,dmd}. Recent studies have further explored hierarchical representation alliance for multimodal learning~\citep{AHRA}, hierarchical semantic learning under missing modalities~\citep{HSL-TMM}, shared--private branch rebalancing~\citep{DBR}, and governed two-stage agent collaboration~\citep{GCL}. Emotion prediction in conversation (EPC) makes the next state an explicit target by predicting the emotion of a forthcoming utterance from the preceding dialogue, before that utterance is observed~\citep{shi20h_interspeech,shi23e_interspeech,shi24d_interspeech}. Because such predictions are available before a change is expressed, they could support anticipatory dialogue understanding, early monitoring of emotion changes, and context-sensitive response preparation. This motivates our central question: can multimodal representations be learned as predictive semantic states, rather than only as features for current-label recognition?

The observed task label is only a many-to-one projection of a richer task-relevant state. Let $\mathbf{S}_t$ denote the semantic world state induced by the observed multimodal history $y_t=\pi(\mathbf{S}_t)+\epsilon_t,$ where $\pi(\cdot)$ is a task-dependent projection and $\epsilon_t$ represents annotation ambiguity or task noise. Since $\pi(\cdot)$ is generally many-to-one, two histories may satisfy $y_t^{i}=y_t^{j}, \qquad y_{t+1}^{i}\neq y_{t+1}^{j}$. An encoder optimized only for $y_t$ has no explicit incentive to retain the evidence required to distinguish these transitions and may produce $\mathbf{z}_t^{i}\approx\mathbf{z}_t^{j}$. We term this representation failure \textbf{Semantic Transition Aliasing} (STA). Although the resulting representation may remain effective for current recognition, it can be insufficient for anticipatory multimodal understanding. \rev{STA concerns evidence that the history contains, not transitions that are unpredictable because of stochastic dynamics or annotation ambiguity (Sec.~\ref{subsec:problem}).} 

\begin{figure*}[t]
    \centering
    \includegraphics[width=1\linewidth]{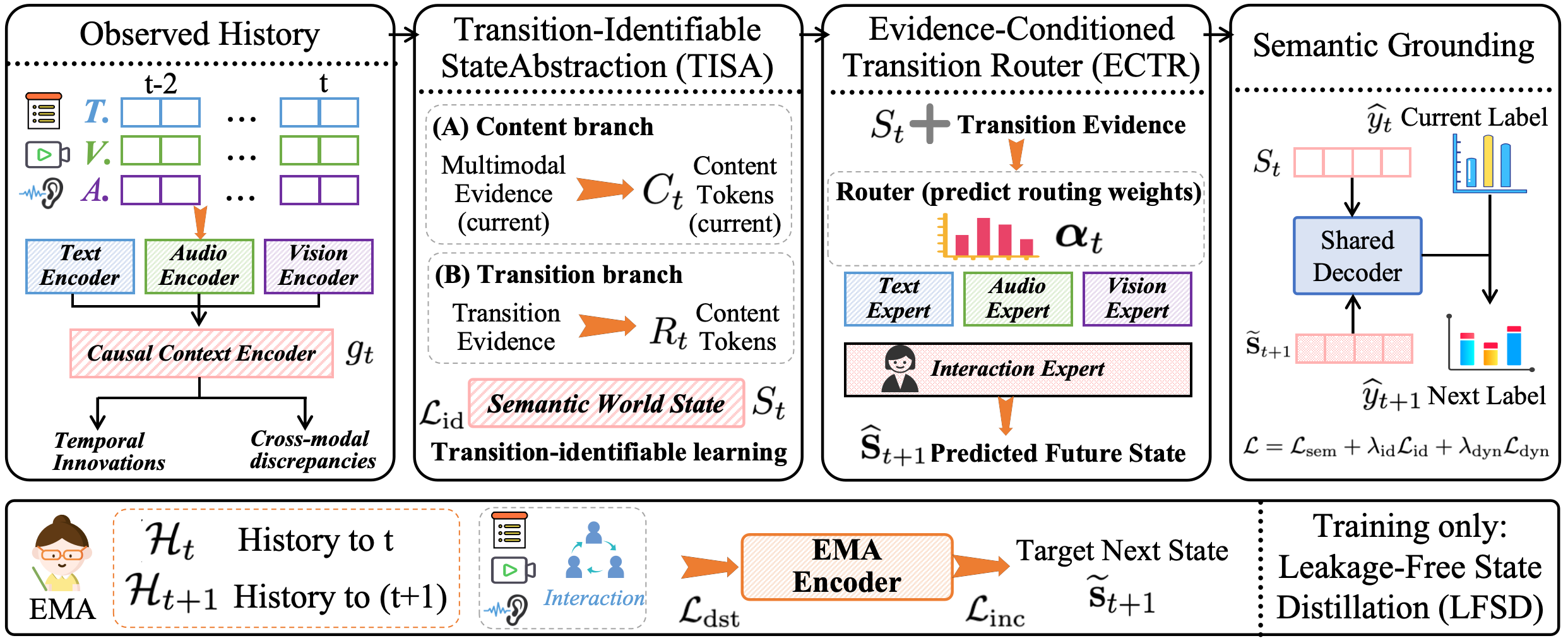}
    \caption{Overview of PSWS. Given past-only multimodal history, TISA separates current semantic content from transition-relevant evidence to construct the semantic world state. ECTR then predicts a routed state increment through modality-specific and interaction experts, producing the one-step future state. LFSD provides leakage-free future-state supervision during training, while a shared decoder grounds both current and predicted states in the same semantic space.}
    \label{fig:PSWS}
\end{figure*}

Several lines of multimodal research partially address the phenomena underlying STA~\citep{CMAD,M3Nt}. Context-aware graph models capture temporal and cross-modal dependencies, while GraphSmile further introduces an auxiliary sentiment dynamics perception task to distinguish sentiment shifts between utterances~\citep{GraphSmile,joyful} (More Related Work in Appendix~\ref{appendix:related work}). Representation-learning methods preserve heterogeneous evidence by decomposing multimodal features into shared and modality-specific components or contrastively learned similarity and dissimilarity components~\citep{misa,confede}. Adaptive expert and routing methods further adjust the contributions of modalities or interaction paths according to individual samples~\citep{EMOE,d2r}. These strategies improve contextual sensitivity, feature specialization, and sample-adaptive fusion, but they remain primarily optimized for current-label recognition or explicit shift discrimination. They do not require the current representation to distinguish histories that share the same current label but imply different next states, nor do they jointly model an explicit latent-state increment with future-state supervision under a strictly past-only predictor. Consequently, they can capture aspects of semantic dynamics without directly resolving the representation-level cause of STA. At a broader world-modeling level, PSM-WSM explores predictive sufficiency for multimodal world social modeling, emphasizing the retention of information relevant to future dynamics~\citep{PSM-WSM}. In contrast, PSWS specifically addresses semantic transition aliasing in conversational understanding by learning transition-aware semantic states and their one-step evolution under past-only inference. Addressing semantic transition aliasing requires solving three coupled challenges. First, the state representation must preserve transition-relevant distinctions without sacrificing current semantic recognition. Second, semantic evolution is sample-dependent: a transition may be driven primarily by language in one case, by acoustic or visual changes in another, or by cross-modal inconsistency in a third. Third, standard multimodal datasets provide task labels but no explicit latent-state annotations. Future observations can be used as training targets, but they must not be used as predictor inputs under a past-only inference protocol.

We propose PSWS, a Multimodal Semantic World-State Model for one-step predictive multimodal understanding. Given only the observed history \rev{$\mathcal{H}_t$}, PSWS constructs a task-grounded semantic state \rev{$\mathbf{S}_t$}, predicts its next state $\widehat{\mathbf{S}}_{t+1}$, and decodes both the current and future labels. PSWS is not intended to reconstruct the physical world or infer unobservable private mental states; instead, it learns a compact semantic state grounded in observable multimodal interaction. The model integrates three components: Transition-Identifiable State Abstraction, Evidence-Conditioned Transition Routing, and Leakage-Free State Distillation. Together, they encourage the state to remain discriminative for the present while preserving information predictive of one-step semantic evolution. Our contributions are summarized as follows:
\begin{itemize} 
 \item We identify Semantic Transition Aliasing, a representation failure where histories with the same current label but different subsequent transitions are collapsed by current-label-oriented learning, and we formalize multimodal understanding as task-grounded predictive semantic-state learning.
 \item We propose PSWS, which combines transition-identifiable state abstraction, evidence-conditioned residual transition routing, and leakage-free future-state distillation to model one-step semantic evolution from past-only multimodal evidence.
 \item We introduce transition-oriented evaluation protocols, including supervision-matched causal baselines, transition-signature retrieval, separation margin, and changed-transition prediction, to directly assess whether learned states preserve transition-relevant semantic information.
\end{itemize}




\section{Method}
\label{sec:method}

\subsection{Problem Formulation}
\label{subsec:problem}

We consider a temporally ordered multimodal sequence $\mathcal{X}
=\left\{\left(\mathbf{X}_t^{T},\mathbf{X}_t^{A},\mathbf{X}_t^{V}\right) \right\}_{t=1}^{L},$ where $T$, $A$, and $V$ denote the textual, acoustic, and visual modalities. The observable history at time $t$ is $\mathcal{H}_t
=\left\{\mathbf{X}_{1}^{T,A,V},\ldots,\mathbf{X}_{t}^{T,A,V}\right\}.$ A transition pair $(t,t+1)$ is retained only when both observations belong to the same sequence. Given $\mathcal{H}_t$, PSWS constructs the current semantic world state $\mathbf{S}_t$ and predicts its next state $\mathcal{H}_t\longrightarrow
\mathbf{S}_t\longrightarrow\widehat{\mathbf{S}}_{t+1},$ with current and future labels decoded from $\mathbf{S}_t$ and $\widehat{\mathbf{S}}_{t+1}$, respectively. A valid state should retain information for both current and future semantic decoding:
\begin{equation}
p(y_t\mid\mathcal{H}_t)
\approx
p(y_t\mid\mathbf{S}_t),
\qquad
p(y_{t+1}\mid\mathcal{H}_t)
\approx
p(y_{t+1}\mid\mathbf{S}_t).
\end{equation}

\rev{Throughout this work, future prediction refers to one-step semantic-state prediction from the observed history ($H_t$). Specifically, PSWS predicts ($\hat{S}_{t+1}$) from ($S_t$), rather than recursively generating subsequent states. Such recursive prediction would require modality-specific innovations and cross-modal discrepancies at future steps, which are not available from ($H_t$) and are not explicitly generated by the current formulation. Accordingly, PSWS is designed for past-only one-step prediction rather than autonomous multi-step forecasting.}

We define potentially aliased sample pairs as $\mathcal{A}=\left\{(i,j)
\;\middle|\;y_t^{i}=y_t^{j},\;y_{t+1}^{i}\neq y_{t+1}^{j}\right\}.$ Semantic transition aliasing occurs when pairs in $\mathcal{A}$ are mapped to excessively similar representations. \rev{The pairs are only potentially aliased, because a realized next label is one outcome of a transition that may be stochastic or ambiguously annotated. STA concerns the next-label information that the history contains but a representation $\mathbf{z}_t=f(\mathcal{H}_t)$ discards. With the current and next labels as random variables $Y_t$ and $Y_{t+1}$, this discarded information is the conditional mutual information
\[
I(Y_{t+1};\mathcal{H}_t\mid\mathbf{z}_t,Y_t)=H(Y_{t+1}\mid\mathbf{z}_t,Y_t)-H(Y_{t+1}\mid\mathcal{H}_t,Y_t),
\]
where the identity holds because $\mathbf{z}_t$ is a function of $\mathcal{H}_t$. The second entropy is the uncertainty left by the history and the current label, which no representation can reduce. Aliasing is the excess of the first entropy over the second, not the unpredictability of the transition itself. Conditioning on $Y_t$ only compares histories with the same current label, which is never an input of the predictor.} PSWS addresses this problem through transition-identifiable abstraction, evidence-conditioned transition modeling, and leakage-free future-state supervision.

As shown in Fig.~\ref{fig:PSWS}, PSWS is an action-free, task-relevant, and one-step semantic world-state model. It summarizes the semantic condition observable from multimodal interaction history and predicts its short-term evolution. It does not attempt to reconstruct the complete physical environment, infer an unobservable private mental state, or model the full distribution of long-term futures. \rev{In this sense, a semantic world state is a task-grounded predictive state conditioned on the observed history, defined by semantic grounding through the shared decoder and by explicit one-step evolution through the residual transition. The term implies neither general Markov sufficiency nor action-conditioned simulation.}

\subsection{Multimodal Evidence Encoding}
\label{subsec:encoding}

For modality $m\in\mathcal{M}=\{T,A,V\}$, we compute $\mathbf{Z}_t^{m}
=\operatorname{LN}\left(\operatorname{Proj}_{m}\left(f_m(\mathbf{X}_t^{m})
\right)+\mathbf{P}_t^{m}\right)\in\mathbb{R}^{L_m\times d},$ where $f_m(\cdot)$ is the modality-specific encoder, $\operatorname{Proj}_m(\cdot)$ maps its output to dimension $d$, and $\mathbf{P}_t^{m}$ denotes positional encoding. An attentive pooling operator produces an observation-level descriptor $\mathbf{u}_t^{m}=\operatorname{Pool}\left(\mathbf{Z}_t^{m}\right).$ A causal context encoder then summarizes the observed multimodal history $\mathbf{g}_t=\operatorname{CtxEnc}\left([\mathbf{u}_1^{T};\mathbf{u}_1^{A};\mathbf{u}_1^{V}],\ldots,[\mathbf{u}_t^{T};\mathbf{u}_t^{A};\mathbf{u}_t^{V}]\right).$ We describe modality-specific changes using the temporal innovation $\boldsymbol{\delta}_t^{m}=\mathbf{u}_t^{m}-\mathbf{u}_{t-1}^{m},$ where $\boldsymbol{\delta}_1^{m}$ is initialized to zero. Cross-modal discrepancy is defined as $\kappa_t^{mn}=1-\cos\left(\mathbf{W}_{m}\mathbf{u}_t^{m},
\mathbf{W}_{n}\mathbf{u}_t^{n}\right),\quad(m,n)\in\{(T,A),(T,V),(A,V)\}.$ We collect the three discrepancies as $\boldsymbol{\kappa}_t
=[\kappa_t^{TA},\kappa_t^{TV},\kappa_t^{AV}]$. The innovations capture modality-wise changes, whereas $\boldsymbol{\kappa}_t$ represents cross-modal agreement or contradiction.

\subsection{Transition-Identifiable State Abstraction (TISA)}
\label{subsec:tisa}

TISA separates current semantic content from transition-relevant evidence and explicitly preserves differences among distinct future transitions. \rev{Because a representation trained only for the current label can underrepresent cues that do not affect current classification but inform the next change, TISA extracts the two kinds of evidence with separate query banks and fuses them into one state.}

\textbf{Content and Transition Tokens.} We introduce two learnable query banks $\mathbf{Q}^{c},\mathbf{Q}^{r}
\in\mathbb{R}^{K\times d}.$ The content branch attends to the current multimodal evidence:
\begin{equation}
\mathbf{E}_t=
[
\mathbf{Z}_t^{T};
\mathbf{Z}_t^{A};
\mathbf{Z}_t^{V};
\mathbf{W}_{g}\mathbf{g}_t
],
\qquad
\mathbf{C}_t=
\operatorname{Attn}
\left(
\mathbf{Q}^{c},
\mathbf{E}_t,
\mathbf{E}_t
\right).
\label{eq:content_tokens}
\end{equation}

For transition modeling, we construct modality descriptors $\mathbf{d}_t^{m}
=\mathbf{W}_{d}^{m}[\mathbf{u}_t^{m};\boldsymbol{\delta}_t^{m}],
\qquad m\in\{T,A,V\},$ and a discrepancy descriptor $\mathbf{d}_t^{\kappa}
=\mathbf{W}_{\kappa}\boldsymbol{\kappa}_t.$ The transition evidence and tokens are:
\begin{equation}
\mathbf{D}_t=
[
\mathbf{d}_t^{T};
\mathbf{d}_t^{A};
\mathbf{d}_t^{V};
\mathbf{d}_t^{\kappa};
\mathbf{W}_{g}^{r}\mathbf{g}_t
],
\qquad
\mathbf{R}_t
=
\operatorname{Attn}
\left(
\mathbf{Q}^{r},
\mathbf{D}_t,
\mathbf{D}_t
\right).
\label{eq:transition_tokens}
\end{equation}

Since $\mathbf{C}_t$ and $\mathbf{R}_t$ originate from different query banks, we align them through cross-attention rather than direct index-wise addition $\mathbf{F}_t=\operatorname{Attn}\left(\mathbf{C}_t,\mathbf{W}_{r}\mathbf{R}_t,\mathbf{W}_{r}\mathbf{R}_t\right).$ The semantic world state is $\mathbf{S}_t=\operatorname{LN}\left(\mathbf{C}_t+\mathbf{F}_t
\right)\in\mathbb{R}^{K\times d}.$

\textbf{Transition-Identifiable Learning.}

For each valid transition, we define its semantic transition signature $\boldsymbol{\sigma}_t=(y_t,y_{t+1}).$ Samples sharing the same signature form positive pairs, whereas samples with the same current label but different next labels are emphasized as hard negatives. We project the pooled transition tokens as $\mathbf{r}_i
=\operatorname{Norm}\left(q_{\psi}\left(\operatorname{Pool}(\mathbf{R}_i)
\right)\right),$ and define $\mathcal{P}(i)=\left\{p\neq i\mid
\boldsymbol{\sigma}_p=\boldsymbol{\sigma}_i\right\}.$ The negative weighting coefficient is $w_{ia}
=1+\gamma\mathbb{I}\left[y_t^{a}=y_t^{i}\land y_{t+1}^{a}\neq y_{t+1}^{i}\right].$ The transition-identifiable objective is
\begin{equation}
\mathcal{L}_{\mathrm{id}}
=-\sum_i
\frac{1}{|\mathcal{P}(i)|}
\sum_{p\in\mathcal{P}(i)}
\log
\frac{
\exp
\left(
\operatorname{sim}(\mathbf{r}_i,\mathbf{r}_p)/\rho
\right)
}{
\sum_{a\neq i}
w_{ia}
\exp
\left(
\operatorname{sim}(\mathbf{r}_i,\mathbf{r}_a)/\rho
\right)
},
\label{eq:id_loss}
\end{equation}
where $\rho$ is the temperature. A transition-balanced sampler or memory queue ensures that each anchor has at least one positive sample. Unlike conventional class-level contrastive learning, $\mathcal{L}_{\mathrm{id}}$ preserves distinctions that are irrelevant to the current label but predictive of future transitions. \rev{$\mathcal{L}_{\mathrm{id}}$ uses realized next labels as empirical supervision for the predictive information of Sec.~\ref{subsec:problem} and does not estimate that information, so highly stochastic or ambiguous transitions make the supervision imperfect. When up to $20\%$ of the next-label assignments are permuted, Future Macro-F1 decreases gradually and stays above that of PSWS without $\mathcal{L}_{\mathrm{id}}$ (Appendix~\ref{app:perturb}).}

\subsection{Evidence-Conditioned Transition Router}
\label{subsec:ectr}

Semantic evolution may be driven by different evidence across samples. ECTR therefore models textual, acoustic, visual, and cross-modal state increments.

For each modality, we define $\Delta\mathbf{S}_t^{m}=\mathcal{T}_{m}
\left(\mathbf{S}_t,\mathbf{d}_t^{m}\right), m\in\{T,A,V\},$ where $\mathcal{T}_m$ is an evidence-conditioned transition expert. A cross-modal expert models interaction-driven changes $\Delta\mathbf{S}_t^{I}
=\mathcal{T}_{I}\left(\mathbf{S}_t,[\mathbf{d}_t^{T};\mathbf{d}_t^{A};
\mathbf{d}_t^{V};\mathbf{d}_t^{\kappa}]\right).$ The routing weights are predicted from the current state and transition evidence, $\boldsymbol{\alpha}_t=\operatorname{softmax}\left(
\Phi_{\alpha}[
\operatorname{Pool}(\mathbf{S}_t);
\boldsymbol{\delta}_t^{T};
\boldsymbol{\delta}_t^{A};
\boldsymbol{\delta}_t^{V};
\boldsymbol{\kappa}_t
]
\right),$ where $\boldsymbol{\alpha}_t
=
[
\alpha_t^{T},
\alpha_t^{A},
\alpha_t^{V},
\alpha_t^{I}
], \sum_{e}\alpha_t^{e}=1.$ The routed state increment is $\Delta\widehat{\mathbf{S}}_t$. We obtain the predicted future state through residual evolution:
\begin{equation}
\Delta\widehat{\mathbf{S}}_t
=
\sum_{m\in\{T,A,V\}}
\alpha_t^{m}
\Delta\mathbf{S}_t^{m}
+
\alpha_t^{I}
\Delta\mathbf{S}_t^{I}.
\qquad
\widetilde{\mathbf{S}}_{t+1}
=
\mathbf{S}_t
+
\Delta\widehat{\mathbf{S}}_t,
\qquad
\widehat{\mathbf{S}}_{t+1}
=
\operatorname{LN}
\left(
\widetilde{\mathbf{S}}_{t+1}
\right).
\label{eq:future_state}
\end{equation}
This formulation models how the current semantic world state changes, rather than generating an unrelated future representation.

\subsection{Leakage-Free State Distillation}
\label{subsec:lfsd}

Multimodal datasets provide semantic labels but no latent-state annotations. LFSD therefore uses future observations only to construct training targets and never exposes them to the student predictor. Let $\Phi_{\theta}$ denote the student state encoder. Its EMA teacher $\Phi_{\bar{\theta}}$ is updated as $\bar{\theta}\leftarrow
\mu\bar{\theta}+(1-\mu)\theta.$ The teacher produces stop-gradient targets, $\mathbf{S}_t^{\star}=\operatorname{sg}
\left(\Phi_{\bar{\theta}}(\mathcal{H}_t)\right),$ $\mathbf{S}_{t+1}^{\star}=\operatorname{sg}
\left(\Phi_{\bar{\theta}}(\mathcal{H}_{t+1})\right).$ These targets represent slowly evolving semantic encodings of the observed continuation rather than externally annotated latent states. To avoid assuming strict token-wise correspondence, distillation is performed in the pooled state space. $\mathbf{s}_t=\operatorname{Pool}(\mathbf{S}_t)$, 
$\widetilde{\mathbf{s}}_{t+1}=\operatorname{Pool}(\widetilde{\mathbf{S}}_{t+1})$, 
$\widehat{\mathbf{s}}_{t+1}=\operatorname{Pool}(\widehat{\mathbf{S}}_{t+1})$, 
and $\mathbf{s}_t^{\star}=\operatorname{Pool}(\mathbf{S}_t^{\star})$, 
$\mathbf{s}_{t+1}^{\star}=\operatorname{Pool}(\mathbf{S}_{t+1}^{\star})$. The destination loss aligns the predicted and teacher future states $\mathcal{L}_{\mathrm{dst}}$. We additionally supervise the semantic increment $\mathcal{L}_{\mathrm{inc}}$. The dynamics objective is $\mathcal{L}_{\mathrm{dyn}}=\mathcal{L}_{\mathrm{dst}}
+\eta\mathcal{L}_{\mathrm{inc}}.$ At inference $\widehat{\mathbf{S}}_{t+1}=\mathcal{F}_{\theta}
\left(\mathcal{H}_t\right),$ and neither the future observation nor the EMA teacher is required. \rev{The future target is restricted to the immediate successor (t+1). LFSD provides training supervision for this one-step prediction but does not introduce a recursive mechanism for generating subsequent future states.}

\begin{equation}
\mathcal{L}_{\mathrm{dst}}
=
1-
\cos
\left(
\widehat{\mathbf{s}}_{t+1},
\mathbf{s}_{t+1}^{\star}
\right),
\qquad
\mathcal{L}_{\mathrm{inc}}
=
\frac{1}{d}
\left\|
\left(
\widetilde{\mathbf{s}}_{t+1}
-
\mathbf{s}_t
\right)
-
\operatorname{sg}
\left(
\mathbf{s}_{t+1}^{\star}
-
\mathbf{s}_t^{\star}
\right)
\right\|_1 .
\label{eq:prediction_losses}
\end{equation}

\subsection{Semantic Grounding and Overall Objective}
\label{subsec:objective}

A shared decoder $h(\cdot)$ maps the current and predicted states into the same task space, $\widehat{y}_t=h(\operatorname{Pool}(\mathbf{S}_t))$ and
$\widehat{y}_{t+1}=h(\operatorname{Pool}(\widehat{\mathbf{S}}_{t+1}))$. The semantic objective is $\mathcal{L}_{\mathrm{sem}}$ ($\mathcal{L}_{\mathrm{sem}}
=\ell(\widehat{y}_t,y_t)+\beta\ell(\widehat{y}_{t+1},y_{t+1})$), where $\ell(\cdot)$ is the task loss and $\beta$ balances current and future decoding. The complete training objective is $\mathcal{L}$ ($\mathcal{L}=\mathcal{L}_{\mathrm{sem}}
+\lambda_{\mathrm{id}}\mathcal{L}_{\mathrm{id}}
+\lambda_{\mathrm{dyn}}\mathcal{L}_{\mathrm{dyn}}$). Here, $\mathcal{L}_{\mathrm{sem}}$ provides task grounding, $\mathcal{L}_{\mathrm{id}}$ prevents transition-distinct histories from collapsing, and $\mathcal{L}_{\mathrm{dyn}}$ supervises the future-state destination and increment without future-input leakage. Current-state supervision applies to every valid observation, whereas transition-specific objectives are computed only for observations with a valid within-sequence successor.

\section{Experiments}
\label{sec:experiments}

\subsection{Experimental setup}
\label{subsec:setup}

\textbf{Datasets and Evaluation Protocols.}
We evaluate PSWS on IEMOCAP-6, IEMOCAP-4~\citep{IEMOCAP},
MELD~\citep{Meld}, and CMU-MOSEI~\citep{Cmu-mosei}. IEMOCAP and MELD are
used for current recognition and one-step future prediction, while
CMU-MOSEI is used for current-state recognition under the same past-only
encoding protocol. Dataset splits are performed before transition
construction to avoid cross-sequence leakage, and each transition pair
$(t,t+1)$ is retained only within the same original sequence. Under the unified causal protocol, predictors access observations up to time $t$ only. For controlled reproductions of non-causal baselines, future context is removed by replacing bidirectional operations with causal counterparts. We further verify the protocol by perturbing future observations
and confirming unchanged predictions. Additional dataset statistics are
provided in Appendix~\ref{sec:supp_protocol}.

\textbf{Baselines.} 
Current-recognition baseline results reported in GraphSmile~\citep{GraphSmile} are included for contextual reference. The controlled future-prediction baselines in Table~\ref{tab:future_main} are Persistence, Historical Transformer, GraphSmile+Next with current- and future-label supervision, GraphSmile+Transition with a residual transition head, and GraphSmile+Transition+KD with EMA future-state targets. All learned predictors in this table use the unified causal protocol; the GraphSmile variants are causalized. \rev{To separate the effect of $\mathcal{L}_{\mathrm{id}}$ from that of the architecture, we also train GraphSmile+Transition+KD with $\mathcal{L}_{\mathrm{id}}$ (Appendix~\ref{app:matched}).} The external EPC results in Appendix~\ref{appendix-sec:EPC_external} provide additional context and are not modality-matched comparisons.

\textbf{Evaluation Metrics.}
For current recognition, we report accuracy and weighted F1. For future
prediction, we use Future Macro-F1 and Future UAR. \rev{To evaluate semantic transitions, we score the same future-label predictions on the changed set $\Omega=\{t\mid y_{t+1}\neq y_t\}$ of within-dialogue adjacent pairs. Let $F_{1,c}=2\mathrm{TP}_c/(2\mathrm{TP}_c+\mathrm{FP}_c+\mathrm{FN}_c)$ be the F1 score of class $c\in\mathcal{Y}$ on $\Omega$, and $n_c$ the number of samples in $\Omega$ whose next label is $c$. Transition-F1 (Table~\ref{tab:future_main}) weights classes by support, $\sum_{c}n_cF_{1,c}/\sum_{c}n_c$, whereas Shift-MF1 (Table~\ref{tab:aliasing}) averages them uniformly, $|\mathcal{Y}|^{-1}\sum_{c}F_{1,c}$, so the two differ most under class imbalance, as on MELD. The labels that define $\Omega$ are used only for evaluation. The Persistence baseline scores zero on both metrics by construction.} We further report transition-signature retrieval accuracy and
transition-separation margin with class-balanced sampling and dialogue-level
candidate exclusion. Unless otherwise stated, reproduced methods are evaluated over five random seeds.

\textbf{Implementation Details.}
All controlled models use identical multimodal features and data splits, the same optimizer family, and causal context constraints. PSWS hyperparameters are
selected only on the validation set. Unless otherwise specified, results are
averaged over five seeds, with checkpoints selected by validation Future
Macro-F1 for future prediction and weighted F1 for current recognition.
Dataset statistics, the evaluation protocol, and computational cost are provided in the appendix.



\begin{table*}[t]
\centering
\caption{Current-state recognition under the GraphSmile MERC setting. $\dagger$ denotes published baseline results reported in GraphSmile~\citep{GraphSmile}.}
\small
\begin{adjustbox}{max width=\textwidth}
\setlength{\tabcolsep}{1.5pt}
\renewcommand{\arraystretch}{1.0}
\begin{tabular}{l|cc|cc|cc|cc}
\toprule
\multirow{2}{*}{Method}
& \multicolumn{2}{c|}{IEMOCAP-6 (\%)}
& \multicolumn{2}{c|}{IEMOCAP-4 (\%)}
& \multicolumn{2}{c|}{MELD (\%)}
& \multicolumn{2}{c}{CMU-MOSEI (\%)} \\
& ACC & WF1 & ACC & WF1 & ACC & WF1 & ACC & WF1 \\
\midrule
\midrule
DialogueCRN$^\dagger$ & 68.70 & 68.82 & 81.34 & 81.28
& 62.38 & 63.32 & 37.88 & 26.55 \\
MMGCN$^\dagger$ & 67.10 & 66.81 & 79.75 & 79.72
& 66.02 & 64.55 & 45.67 & 44.11 \\
MM-DFN$^\dagger$ & 69.44 & 68.83 & 80.91 & 80.83
& 67.05 & 65.21 & 45.29 & 42.98 \\
SACL-LSTM$^\dagger$ & 70.55 & 70.60 & 80.70 & 80.74
& 64.52 & 64.55 & 38.60 & 25.95 \\
M3Net$^\dagger$ & 70.92 & 71.07 & 83.67 & 83.57
& 66.59 & 65.83 & 43.67 & 41.12 \\
GraphSmile$^\dagger$ & 72.77 & 72.81 & 86.53 & 86.52
& 67.70 & 66.71 & 46.82 & 44.93 \\
\midrule
\textbf{PSWS (Ours)}
& \textbf{74.08$\pm$0.26} & \textbf{74.19$\pm$0.24}
& \textbf{87.48$\pm$0.18} & \textbf{87.56$\pm$0.17}
& \textbf{68.34$\pm$0.22} & \textbf{67.52$\pm$0.23}
& \textbf{47.78$\pm$0.31} & \textbf{45.98$\pm$0.33} \\
\bottomrule
\end{tabular}
\label{tab:main_merc}
\end{adjustbox}
\end{table*}

\begin{table*}[t]
\centering
\caption{One-step future-state prediction under the unified causal protocol. \rev{Learned models are averaged over five seeds, and $\pm$ denotes the standard deviation.}}
\small
\begin{adjustbox}{max width=\textwidth}
\setlength{\tabcolsep}{1.5pt}
\renewcommand{\arraystretch}{1.0}
\begin{tabular}{l|ccc|ccc}
\toprule
\multirow{2}{*}{Method}
& \multicolumn{3}{c|}{IEMOCAP-4 (\%)}
& \multicolumn{3}{c}{MELD (\%)} \\
& Future UAR & Future M-F1 & Transition-F1
& Future UAR & Future M-F1 & Transition-F1 \\
\midrule
\midrule
Persistence
& 61.40 & 60.72 & 0.00
& 38.82 & 37.94 & 0.00 \\
Historical Transformer
& 77.20 & 76.65 & 65.30
& 43.62 & 43.05 & 52.40 \\
GraphSmile+Next
& 79.61 & 79.18 & 67.10
& 45.06 & 44.52 & 54.20 \\
GraphSmile+Transition
& 81.14 & 80.72 & 69.40
& 46.08 & 45.51 & 55.90 \\
GraphSmile+Transition+KD
& 81.76 & 81.32\rev{$\pm$0.45} & 70.30
& 46.68 & 46.12\rev{$\pm$0.58} & 57.00 \\
\midrule
\textbf{PSWS (Ours)}
& \textbf{82.93$\pm$0.36}
& \textbf{82.55$\pm$0.38}
& \textbf{72.80$\pm$0.44}
& \textbf{48.06$\pm$0.48}
& \textbf{47.42$\pm$0.50}
& \textbf{59.00$\pm$0.55} \\
\bottomrule
\end{tabular}
\label{tab:future_main}
\end{adjustbox}
\end{table*}

\subsection{Results: Current Semantic Understanding}


Table~\ref{tab:main_merc} reports the current-state recognition results under the GraphSmile MERC setting. PSWS achieves the best ACC and WF1 results across all four datasets. Compared with the strongest baseline, GraphSmile, PSWS improves WF1 by $1.38$, $1.04$, $0.81$, and $1.05$ points on IEMOCAP-6, IEMOCAP-4, MELD, and CMU-MOSEI, respectively. The corresponding ACC improvements are $1.31$, $0.95$, $0.64$, and $0.96$ points. These comparisons summarize current-recognition performance relative to published references; the controlled causal results are reported separately in Table~\ref{tab:future_main}. Notably, the improvements are obtained across both dyadic and multiparty conversations and across emotion or sentiment label spaces with different granularities, indicating that the benefit is not restricted to a particular dataset or interaction structure. The gains on current-state recognition remain moderate relative to those observed on transition-oriented metrics. This result is consistent with the intended role of PSWS: the model primarily preserves information relevant to future semantic evolution, while improving current recognition as a secondary benefit. The comparatively smaller improvement on MELD should also be interpreted in the context of its pronounced class imbalance and dominant neutral category, which limit the attainable gains in aggregate ACC and WF1.

Under the coarsened MSAC setting (Appendix~\ref{appendix-sec:MSAC}), PSWS improves GraphSmile's WF1 by $0.69$-$0.92$ points and ACC by $0.64$--$0.84$ points across the four datasets, showing that the benefit persists under the three-class sentiment evaluation.

\subsection{One-Step Future Semantic State Prediction}

As a contextual external reference, Appendix~\ref{appendix-sec:EPC_external} compares PSWS with dedicated EPC methods. Because prior EPC methods use Text+Speech whereas PSWS uses Text+Audio+Vision, we do not treat this comparison as a controlled ranking. The supervision-, modality-, and causality-matched evaluation below provides the primary evidence.

\textbf{Unified Causal Transition Protocol.} 
Table~\ref{tab:future_main} compares PSWS with direct forecasting and latent-transition baselines under the same causal protocol. The Persistence baseline obtains relatively strong future-label performance because consecutive semantic states frequently remain unchanged, but its Transition-F1 is zero by construction. This result shows that semantic continuity alone cannot capture actual state changes. The learned baselines exhibit a clear progression. Historical Transformer improves over Persistence by modeling the observed multimodal history. GraphSmile+Next further benefits from the contextual and sentiment-dynamic representations learned by GraphSmile. Introducing an explicit residual transition function in GraphSmile+Transition produces additional gains, while future-state distillation in GraphSmile+Transition+KD further improves both future-label prediction and transition detection. These comparisons confirm that explicit transition modeling and latent future-state supervision are both useful for one-step semantic forecasting. PSWS consistently outperforms all controlled baselines. Compared with GraphSmile+Transition+KD, the strongest competing variant, PSWS improves Future UAR, Future M-F1, and Transition-F1 by $1.17$, $1.23$, and $2.50$ points on IEMOCAP-4, respectively. On MELD, the corresponding improvements are $1.38$, $1.30$, and $2.00$ points. \rev{Over the five matched seeds, the paired 95\% confidence intervals of these Future M-F1 improvements are $[0.67,1.79]$ and $[0.56,2.04]$ (Appendix~\ref{app:paired}).} The larger gains on Transition-F1 highlight improved performance on samples whose semantic labels change. The advantage over GraphSmile+Transition+KD also shows that the performance improvement cannot be fully explained by attaching a generic transition head or introducing future-state distillation alone. \rev{Part of this advantage comes from the transition-identifiable objective. Trained with the same $\mathcal{L}_{\mathrm{id}}$, GraphSmile+Transition+KD reaches $82.06$ and $46.90$ Future M-F1, and PSWS remains higher by $0.49$ and $0.52$ points, with paired 95\% confidence intervals of $[0.09,0.89]$ and $[0.06,0.98]$ (Appendices~\ref{app:matched} and~\ref{app:paired}). The objective adds $1.46$ and $1.41$ points to PSWS but $0.74$ and $0.78$ points to GraphSmile+Transition+KD, and without it the two architectures are within $0.23$ points of each other. The PSWS architecture therefore gains more from transition-identifiable supervision than the baseline does.} PSWS additionally preserves transition-discriminative evidence through its state abstraction and models sample-dependent transition drivers through evidence-conditioned routing. The consistent gains across IEMOCAP-4 and MELD therefore support the complementarity of transition-identifiable representation learning, evidence-conditioned state evolution, and leakage-free future-state supervision.

\subsection{Ablation Study}

\begin{figure}[t]
\centering
\begin{minipage}[t]{0.49\textwidth}
\vspace{0pt}
\centering
\captionof{table}{Ablation Studies. Cu-F1 denotes current-state
weighted F1, Fu-F1 denotes future macro-F1, and T-F1 denotes
\rev{Transition-F1}.}
\small
\begin{adjustbox}{max width=\linewidth}
\setlength{\tabcolsep}{1.5pt}
\renewcommand{\arraystretch}{1.0}
\begin{tabular}{l|ccc|ccc}
\toprule
\multirow{2}{*}{Variant}
& \multicolumn{3}{c|}{IEMOCAP-4 (\%)}
& \multicolumn{3}{c}{MELD (\%)} \\
& Cu-F1 & Fu-F1 & T-F1
& Cu-F1 & Fu-F1 & T-F1 \\
\midrule
\midrule
\textit{w/o} TISA
& 86.79 & 79.63 & 68.10
& 66.82 & 44.48 & 54.20 \\
\textit{w/o} ECTR
& 87.12 & 80.52 & 69.60
& 67.06 & 45.33 & 55.50 \\
\textit{w/o} LFSD
& 86.91 & 79.88 & 68.90
& 66.90 & 44.72 & 54.80 \\
\textit{w/o} $\mathcal{L}_{\mathrm{id}}$
& 87.28 & 81.09 & 70.40
& 67.21 & 46.01 & 56.70 \\
Abs. state only
& 87.40 & 81.65 & 71.30
& 67.34 & 46.65 & 57.80 \\
\midrule
\textbf{PSWS}
& \textbf{87.56} & \textbf{82.55} & \textbf{72.80}
& \textbf{67.52} & \textbf{47.42} & \textbf{59.00} \\
\bottomrule
\end{tabular}
\label{tab:ablation}
\end{adjustbox}
\end{minipage}\hfill
\begin{minipage}[t]{0.49\textwidth}
\vspace{0pt}
\centering
\includegraphics[width=0.8\linewidth]{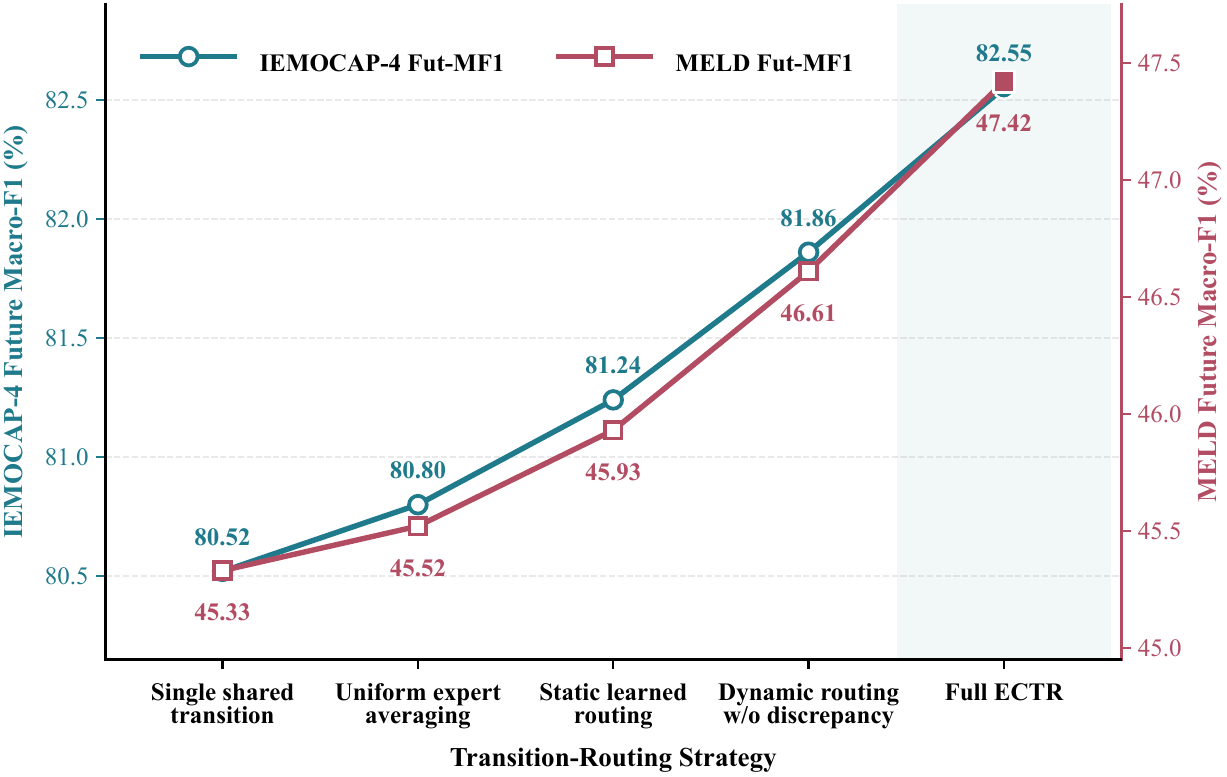}
\caption{Transition Routing Strategies.}
\label{fig:router}
\end{minipage}
\end{figure}

Table~\ref{tab:ablation} evaluates the contribution of each component. Removing TISA causes the largest degradation on future-oriented metrics, showing that separating content tokens from transition-relevant tokens is important for preserving next-state distinctions. Removing LFSD also substantially reduces Future Macro-F1 and \rev{Transition-F1}, indicating that future-state destination and increment supervision provide useful training signals beyond label supervision. Removing ECTR consistently hurts transition prediction, suggesting that a homogeneous transition function is less effective than sample-dependent routing over modality-specific and interaction-specific experts. The transition-identifiable objective further improves performance over architectural separation alone. Across ablations, the drops are larger on future and transition metrics than on current WF1, supporting the claim that the proposed components mainly strengthen predictive state modeling rather than merely increasing classifier capacity.

\subsection{Analysis of Semantic Transition Aliasing}

\begin{table*}[t]
\centering
\caption{Analysis of semantic transition aliasing. Margin measures the similarity gap between samples sharing the same transition signature and those sharing the same current label but having different next labels. Ret@1 denotes transition-signature retrieval accuracy, and Shift-MF1 denotes future macro-F1 on samples satisfying $y_{t+1}\neq y_t$. Ret@1 and Shift-MF1 are percentages; Margin is unitless. \rev{For PSWS, Margin and Ret@1 use the normalized transition embedding $\mathbf{r}_i$ of Sec.~\ref{subsec:tisa}. For GraphSmile variants, the causal history representations are compared after a dimension-matched projection under the same normalization, similarity, sampling, and candidate-exclusion rules. Shift-MF1 and Transition-F1 (Tables~\ref{tab:future_main} and~\ref{tab:ablation}) use the same predictions and samples and differ only in how classes are weighted (Sec.~\ref{subsec:setup}).}}
\begin{tabular}{l|ccc|ccc}
\toprule
\multirow{2}{*}{Representation}
& \multicolumn{3}{c|}{IEMOCAP-4}
& \multicolumn{3}{c}{MELD} \\
& Margin & Ret@1 & Shift-MF1
& Margin & Ret@1 & Shift-MF1 \\
\midrule
\midrule
GraphSmile+Next
& 0.05 & 57.30 & 64.70
& 0.03 & 42.10 & 35.10 \\
GraphSmile+Transition
& 0.10 & 61.60 & 66.80
& 0.07 & 45.80 & 36.40 \\
PSWS w/o $\mathcal{L}_{\mathrm{id}}$
& 0.17 & 68.40 & 68.90
& 0.14 & 50.60 & 37.80 \\
\textbf{PSWS}
& \textbf{0.29} & \textbf{74.10} & \textbf{70.90}
& \textbf{0.24} & \textbf{56.20} & \textbf{39.80} \\
\bottomrule
\end{tabular}
\label{tab:aliasing}
\end{table*}

Table~\ref{tab:aliasing} directly evaluates Semantic Transition Aliasing. GraphSmile+Next shows limited separation between samples with the same current label but different next labels, indicating that future-label supervision alone does not necessarily organize the representation by transition signatures. Adding a generic transition head improves separation, but remains weaker than PSWS. TISA increases the transition margin even without $\mathcal{L}_{id}$, while the full objective further improves retrieval and shift-sensitive prediction. These results suggest that architectural separation and transition-identifiable contrastive learning play complementary roles. \rev{With the architecture fixed, adding $\mathcal{L}_{\mathrm{id}}$ raises the margin by $0.12$ and $0.10$ and Ret@1 by $5.70$ and $5.60$ points on IEMOCAP-4 and MELD, and Shift-MF1 by $2.00$ points on both.} Across the compared representations, larger separation margins are accompanied by higher retrieval accuracy and Shift-MF1. \rev{A frozen-state probe tests whether the next-label information sits in the representation itself. Linear future-label classifiers trained on frozen history representations rank the four models of Appendix~\ref{app:matched} as their full predictors do, with PSWS highest at $81.48$ and $46.34$ Future Macro-F1 (Appendix~\ref{app:probe}). This supports the view that the gain resides in the learned representation rather than only in a more expressive transition head.}

\subsection{Analysis of Evidence-Conditioned Transition Routing}
\label{sec:routing_analysis}

\subsubsection{Effect of Routing Design}

Fig.~\ref{fig:router} compares different routing strategies. Uniformly averaging the transition experts improves over a single shared transition function, suggesting that different evidence sources encode complementary transition patterns. Static learned routing further improves performance but remains inferior to dynamic routing because it cannot adapt its expert preference to individual samples. Conditioning the router on modality innovations and cross-modal discrepancy yields the strongest performance, supporting the usefulness of sample-dependent evidence selection.



\subsubsection{Router-Utility Alignment}

\begin{figure}
    \centering
    \includegraphics[width=1\linewidth]{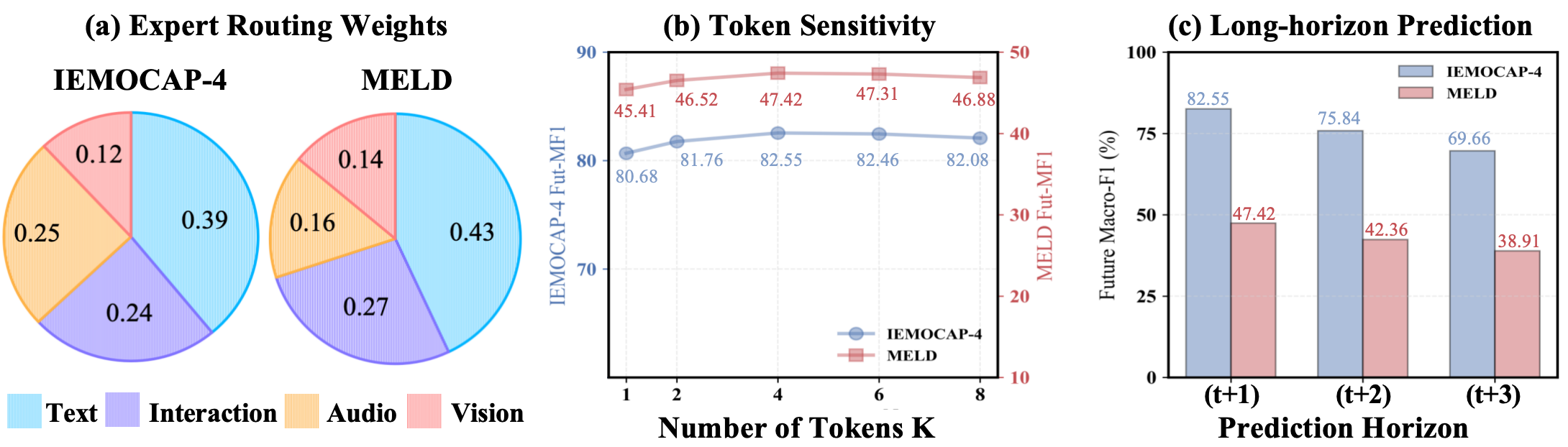}
    \caption{Analysis of dynamic state modeling in PSWS. (a) Distribution of transition expert routing weights across datasets, showing adaptive allocation among different experts. (b) Impact of the shared token number $K$ on future prediction performance. (c) \rev{Future Macro-F1 at horizons $t+1$ to $t+3$ for the model trained with the one-step objective (auxiliary analysis).}}
    \label{fig:6+7+8}
\end{figure}

We further investigate whether the learned routing weights reflect the
actual contribution of each transition branch. For sample $i$ and
branch $e$, we define its counterfactual transition utility as the
increase in future-label prediction loss after removing the
corresponding innovation evidence, $u_{i,e}
=\ell\!\left(\hat{\mathbf{p}}_{i,-e}, y_{i,t+1}\right)
-\ell\!\left(\hat{\mathbf{p}}_{i}, y_{i,t+1}\right),$ where $\hat{\mathbf{p}}_{i}$ and $\hat{\mathbf{p}}_{i,-e}$ denote the future-label distributions predicted with the complete evidence and
with branch $e$ removed, respectively. A larger $u_{i,e}$ indicates
that branch $e$ contributes more strongly to the prediction of sample $i$. We compute the Spearman correlation between the learned routing weights $\alpha_{i,e}$ and the corresponding counterfactual utilities $u_{i,e}$. The resulting correlations are 0.61 on IEMOCAP-4 and 0.56 on MELD, indicating that ECTR generally assigns larger weights to branches whose removal causes greater predictive degradation. This alignment provides evidence that the learned gates reflect sample-dependent transition relevance rather than arbitrary expert preferences. The mean routing distributions are reported in Fig.~\ref{fig:6+7+8}(a). Text receives the largest mean weight, while the interaction expert has mean weights $0.24$ and $0.27$ on IEMOCAP-4 and MELD, respectively; these averages are descriptive and do not replace the sample-level utility analysis above. This analysis should be interpreted as an empirical association, not as a causal identification of modality importance.


\subsection{\rev{State Capacity Analysis}}

\rev{We analyze how much state capacity PSWS needs by varying the shared token number $K$, and we report an auxiliary analysis at horizons beyond the one-step training objective.}

\textbf{State Token Sensitivity.}
We vary the number of shared tokens $K$ in the content and transition query
banks while keeping other components fixed. As shown in
Fig.~\ref{fig:6+7+8}(b), increasing $K$ from 1 to 4 consistently improves
Future Macro-F1 on both datasets, indicating that overly compressed states
cannot fully preserve transition-relevant information. The best performance
is achieved at $K=4$, while further increasing the token number brings no further improvement. This result suggests that effective
future modeling requires an appropriate state capacity rather than simply
increasing representation size.

\textbf{Predictive Horizon Analysis.}
\rev{Fig.~\ref{fig:6+7+8}(c) reports Future Macro-F1 at \(t+1\) to \(t+3\) using the same one-step model. At each step, prediction is conditioned on the observed dialogue history up to the preceding utterance; thus, \(t+2\) and \(t+3\) use intervening observed utterances rather than recursively predicted states. Performance gradually decreases across prediction positions. This auxiliary analysis does not evaluate autonomous closed-loop forecasting, which is left for future work (Sec.~\ref{sec:conclusion}).}

\begin{figure}[ht]
    \centering
    \includegraphics[width=0.6\linewidth]{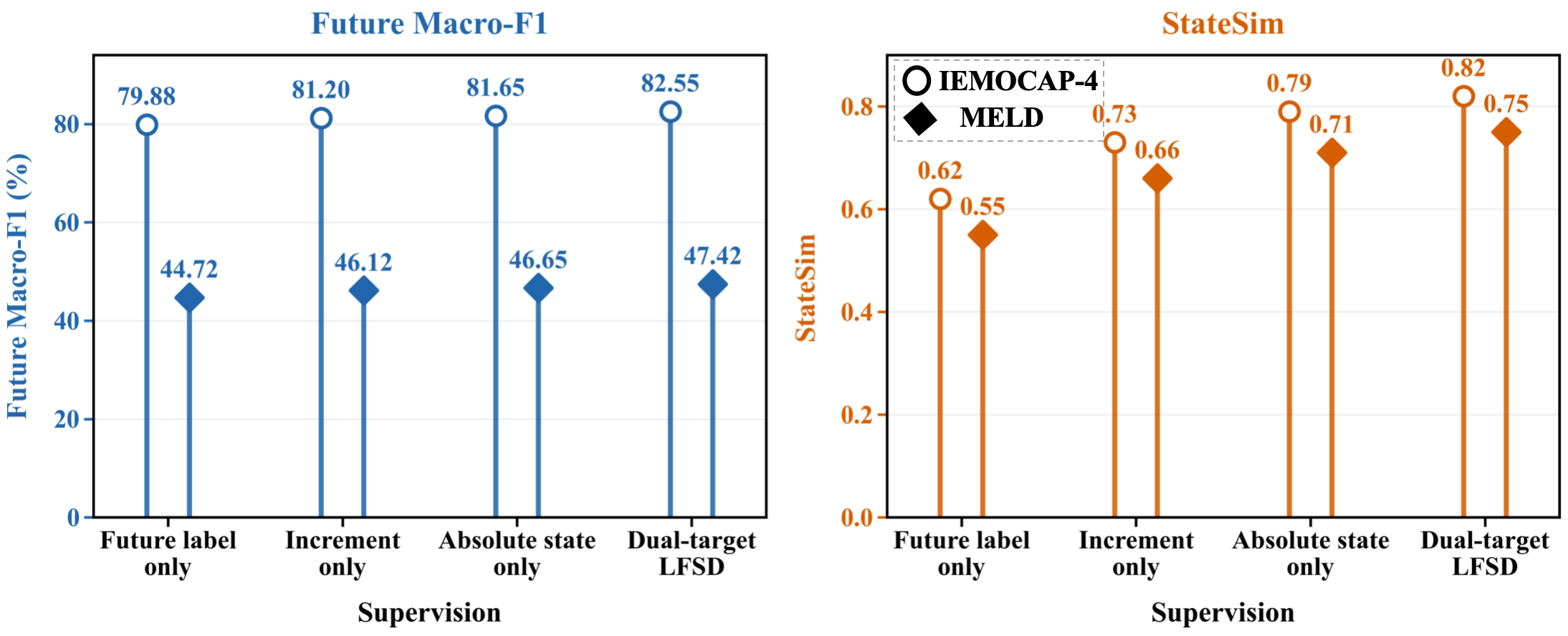}
    \caption{Analysis of leakage-free state distillation. StateSim denotes the cosine similarity between the predicted and teacher future states.}
    \label{fig:lfsd}
\end{figure}

\subsection{Analysis of Leakage-Free State Distillation}
\label{sec:lfsd_analysis}
Fig.~\ref{fig:lfsd} analyzes the two supervision signals in LFSD. Future-label supervision alone provides only task-level constraints and yields the weakest future prediction performance. Increment supervision improves performance by regularizing the direction and magnitude of the predicted state change. Absolute-state supervision provides a direct target for the future semantic destination. Combining the two produces the best results, indicating that destination and increment constraints are complementary. Since future observations are used only to construct stop-gradient teacher targets during training, LFSD does not violate the past-only inference protocol.

\subsection{Efficiency Analysis} 

Relative to GraphSmile, PSWS adds $56.1$--$61.2\%$ per-epoch
runtime and $22.2$--$31.8\%$ GPU memory, with peak usage of about $2.25$ GB (Appendix~\ref{sec:supp_efficiency}). The EMA teacher is training-only, so part of this overhead is absent at inference. \rev{The overhead comes from TISA, ECTR, and LFSD, and removing any one of them lowers Future Macro-F1 by $2.03$--$2.94$ points (Table~\ref{tab:ablation}). Against GraphSmile+Transition+KD trained with the same $\mathcal{L}_{\mathrm{id}}$, PSWS adds $14.9\%$ and $16.4\%$ per-epoch time on IEMOCAP-4 and MELD. Its inference latency and parameter count are $1.15\times$ and $1.20\times$ those of GraphSmile+Transition+KD (Appendix~\ref{app:eff_baselines}). Because the EMA teacher encodes overlapping prefixes separately, computing all teacher states of a sequence in one causal pass removes redundant training computation without changing the student or inference (Appendix~\ref{app:spct}).}

\section{Conclusions}
\label{sec:conclusion}
We studied whether multimodal representations optimized for current recognition also preserve evidence predictive of short-term semantic changes. We formalized Semantic Transition Aliasing as insufficient separation between histories with the same current label \rev{whose evidence predicts different next labels}, and proposed PSWS, a causal predictive semantic-state model combining transition-oriented latent queries, evidence-conditioned state increments, and future-target distillation. PSWS improves over reported current-recognition references and achieves gains in one-step future prediction, changed-transition prediction, and transition-state separation under controlled causal protocols\rev{, including against the strongest baseline trained with the same transition-identifiable objective}. The model remains limited to task-grounded, deterministic, short-horizon prediction and does not represent the full distribution of plausible futures or action-conditioned physical dynamics. \rev{Its gains are measured on offline benchmarks, and whether they translate into better dialogue policies, user satisfaction, or deployed conversational performance remains to be tested.} Extending the framework to stochastic transitions and closed-loop multi-step prediction is left for future work.

\section*{AI use statement}
In this work, we used generative AI tools for paper polishing and grammar proofreading. We have not used generative AI tools for method design or experiments. The grammar of the text polished and proofread using LLM has been verified by the authors for accuracy. We take responsibility for the final content of this work.

\section*{Ethics Statement}
This work studies multimodal emotion and sentiment understanding and short-term semantic prediction using existing benchmarks. PSWS models task labels grounded in observable interactions and is not intended to infer unobservable private mental states. Any application should account for privacy, dataset bias, and the consequences of prediction errors.

\bibliography{iclr2027_conference}
\bibliographystyle{iclr2027_conference}

\appendix

\section{Related Work}
\label{appendix:related work}

\subsection{Multimodal Affective Understanding}

Multimodal affective understanding integrates textual, acoustic, and visual
observations to infer emotion or sentiment. Early fusion methods capture
high-order cross-modal interactions or exchange information across
heterogeneous sequences through cross-modal attention
\citep{TFN,MuLT}. Representation-oriented methods further separate
modality-invariant and modality-specific factors, decompose multimodal
features according to shared and complementary information, or coordinate
representations across semantic levels
\citep{misa,FDMER,confede,TSD,CLCR}. Recent architectures model hierarchical
modal-wise interactions or adapt the contributions of modalities and
interaction paths to individual samples
\citep{GsiT,ALMT,EMOE,d2r,DLF}.

Conversational affective understanding additionally requires temporal,
speaker-related, and cross-utterance context modeling. DialogueCRN performs
contextual reasoning over dialogue histories, whereas MM-DFN dynamically
integrates multimodal contextual evidence
\citep{DialogueCRN,MM-DFN}. SACL-LSTM improves the discriminability of
conversational representations through supervised adversarial contrastive
learning \citep{SACL-LSTM}. Graph-based approaches such as MMGCN and M3Net
represent multimodal and contextual dependencies through graph propagation
\citep{MMGCN,M3Nt}. Joyful combines joint modality fusion with graph
contrastive learning \citep{joyful}. GraphSmile further alternates the
propagation of inter-modal and intra-modal cues and introduces
sentiment-shift classification as an auxiliary objective
\citep{GraphSmile}. These methods cover the principal contextual reasoning,
dynamic fusion, graph propagation, and contrastive learning paradigms
represented by the current-recognition baselines in
Table~\ref{tab:main_merc}. 

A related line of research investigates social interactions
through causal modeling of networked data. Existing studies
distinguish direct and indirect peer effects in observational
networks and estimate dynamic peer effects under evolving
interference structures~\citep{PeerDirect,DynamicPeerEffects}.
These studies focus on causal effect identification in social
networks, whereas PSWS learns predictive semantic states
from past multimodal dialogue observations.

These approaches substantially improve contextual modeling and current-state
recognition. GraphSmile additionally encourages sensitivity to whether
sentiment changes across adjacent utterances. Nevertheless, recognizing a
sentiment shift does not uniquely determine the subsequent semantic state,
because multiple next labels may correspond to a change from the same current
label. Existing objectives therefore do not explicitly require histories with
the same current label but different next labels to remain separated in the
current representation. They also do not model semantic evolution as a
sample-dependent residual transition under a strictly past-only inference
protocol. PSWS addresses these limitations by learning a current semantic
state that remains discriminative for present recognition while preserving
evidence predictive of its one-step evolution.

\subsection{Emotion Prediction in Conversation}

Emotion Prediction in Conversation predicts a forthcoming emotional state
from preceding dialogue context. DEP incorporates the interactive context of
both interlocutors \citep{shi20h_interspeech}. EAMT extends context modeling to
complete multi-utterance turns and multi-speaker conversations
\citep{shi23e_interspeech}. Shi et al. subsequently combine word-level textual
relations, prosodic enhancement, and multimodal fusion for categorical emotion
prediction \citep{shi24d_interspeech}. These studies establish that historical,
speaker-specific, and modality-specific cues provide useful evidence for
future emotion prediction. \rev{EPC differs from emotion recognition in conversation (ERC) in when the information becomes available. ERC identifies an emotional change after it has been expressed, whereas EPC estimates a forthcoming change from the context observed so far. For example, two currently neutral dialogue histories receive the same recognition output, yet differences in vocal tension, lexical context, or interaction dynamics may indicate whether the next state stays neutral or shifts toward frustration.}

The principal output of these methods is the future emotion label. They do
not explicitly construct a current latent state whose internal organization
is evaluated according to subsequent semantic transitions. PSWS instead
constructs a task-grounded state $\mathbf{S}_t$, predicts its residual
evolution to $\widehat{\mathbf{S}}_{t+1}$, and examines whether histories
sharing $y_t$ but differing in $y_{t+1}$ remain distinguishable. The external
EPC results in Table~\ref{tab:epc_external} are therefore reported only as
contextual evidence. Existing EPC methods use Text+Speech inputs, whereas
PSWS uses Text+Audio+Vision, so this comparison is not treated as a
modality-matched ranking.

\subsection{Predictive Representation Learning and Distillation}

Multimodal distillation transfers complementary information across
modality-specific or fused representations to improve affective recognition
\citep{dmd}. Such methods commonly supervise features or predictions
associated with the same observed instance. Predictive representation
learning instead constrains a current representation using a target derived
from an unobserved or subsequent observation. This principle provides a means
of learning future-relevant information without reconstructing the raw future
input.

PSWS applies predictive supervision to task-grounded semantic-state
learning. Its EMA teacher encodes $\mathcal{H}_t$ and
$\mathcal{H}_{t+1}$ only to construct stop-gradient training targets, whereas
the student predictor receives only $\mathcal{H}_t$. LFSD supervises both the
destination of the predicted future state and the corresponding semantic
increment. Unlike conventional feature distillation, each target is
constructed from a valid within-sequence transition and is used to constrain
an explicit state-evolution process. The resulting representation is evaluated
through future-label prediction, changed-transition recognition, and
transition-state separation, while future observations remain unavailable to
the student at inference. Related work has also explored spatial world
modeling from complementary observation domains: SpaMEM~\cite{SpaMEM} investigates dynamic spatial reasoning through perception--memory integration in embodied
environments, while MentalMap~\cite{MentalMap} examines spatial world-model construction
and reasoning from textual descriptions.

\section{Experimental Protocol and Dataset Statistics}
\label{sec:supp_protocol}

We evaluate PSWS on IEMOCAP-6, IEMOCAP-4, MELD, and CMU-MOSEI. IEMOCAP
and MELD provide dialogue-level affective sequences and support both current
recognition and one-step future prediction. CMU-MOSEI provides video-level
multimodal sentiment sequences and is used for current-state recognition under
the same past-only encoding protocol. Dataset partitions are established at
the dialogue or video level before transition construction. A transition pair
$(t,t+1)$ is retained only when both labeled units belong to the same original
sequence. Consequently, no pair crosses a training, validation, or test
boundary.

Every predictor receives observations up to time $t$ only. For a baseline with
bidirectional context, the contextual operator is replaced by its causal
counterpart. For graph-based baselines, the future context window is set to
zero. We additionally perturb observations after $t$ and verify that predictions
conditioned on $\mathcal{H}_t$ remain unchanged. For a partition containing
sequence lengths $\{L_d\}_{d=1}^{D}$, the number of eligible adjacent pairs is
$\sum_{d=1}^{D}(L_d-1)$. The counts in Table~\ref{tab:dataset} satisfy this
identity for every dataset and partition. Train+Val counts are reported before
the validation sequences are separated from that partition.

\begin{table}[t]
\centering
\caption{Dataset statistics and eligible within-sequence adjacent pairs. A labeled unit is an utterance for IEMOCAP and MELD and a labeled video segment for CMU-MOSEI. Train+Val counts are recorded before validation extraction.}
\small
\setlength{\tabcolsep}{6.0pt}
\renewcommand{\arraystretch}{1.20}
\begin{tabular}{l|cc|cc|cc}
\toprule
\multirow{2}{*}{Dataset}
& \multicolumn{2}{c|}{Sequences}
& \multicolumn{2}{c|}{Labeled Units}
& \multicolumn{2}{c}{Adjacent Pairs} \\
& Train+Val & Test
& Train+Val & Test
& Train+Val & Test \\
\midrule
\midrule
IEMOCAP-6 & 120 & 31 & 5,810 & 1,623 & 5,690 & 1,592 \\
IEMOCAP-4 & 120 & 31 & 3,600 & 943 & 3,480 & 912 \\
MELD      & 1,153 & 280 & 11,098 & 2,610 & 9,945 & 2,330 \\
CMU-MOSEI & 2,549 & 646 & 18,198 & 4,662 & 15,649 & 4,016 \\
\bottomrule
\end{tabular}
\label{tab:dataset}
\end{table}

\subsection{Reproducibility and Statistical Protocol}

All controlled methods use the same pre-extracted multimodal features,
sequence partitions, optimizer family, and causal context constraints.
Hyperparameters introduced by PSWS are selected only on the validation set.
Unless otherwise stated, reproduced models are trained with five random seeds (42,1110,1111,1112,1150).
Checkpoints are selected by validation Future Macro-F1 for future prediction
and validation weighted F1 for current recognition. Reported PSWS results use
the mean and standard deviation across the five seeds (42,1110,1111,1112,1150). \rev{Seed-matched paired comparisons with the strongest controlled baselines are reported in Appendix~\ref{app:paired}.} 


\section{Secondary Recognition and External Prediction Context}

\subsection{Coarsened Multimodal Sentiment Recognition}
\label{appendix-sec:MSAC}

Table~\ref{tab:main_msac} evaluates current-state recognition under the
GraphSmile MSAC setting, where the original emotion or sentiment labels are mapped to negative, neutral, and positive sentiment classes. PSWS obtains the highest ACC
and WF1 values on all four datasets. Relative to GraphSmile, the WF1 gains are
$0.84$, $0.72$, $0.69$, and $0.92$ points on IEMOCAP-6, IEMOCAP-4, MELD,
and CMU-MOSEI, respectively. The corresponding ACC gains are $0.83$, $0.73$,
$0.64$, and $0.84$ points.

The gains are generally smaller than those under the fine-grained MERC setting. Coarsening merges several original label categories into one sentiment class, so some transition distinctions evaluated under MERC are no longer visible in the mapped labels. The consistent improvements nevertheless
show that the benefit of predictive semantic-state learning persists after label coarsening and is not limited to fine-grained emotion recognition.

\begin{table*}[htbp]
\centering
\caption{Current-state recognition under the GraphSmile MSAC setting. All values are percentages. $\dagger$ denotes published baseline results reported in GraphSmile; $\ddagger$ denotes PSWS mean $\pm$ standard deviation over five runs. DialogueCRN~\citep{DialogueCRN}, MMGCN~\citep{MMGCN}, MM-DFN~\citep{MM-DFN}, SACL-LSTM~\citep{SACL-LSTM}, M3Net~\citep{M3Nt}, GraphSmile~\citep{GraphSmile}.}
\small
\setlength{\tabcolsep}{5.0pt}
\renewcommand{\arraystretch}{1.2}
\begin{tabular}{l|cc|cc|cc|cc}
\toprule
\multirow{2}{*}{Method}
& \multicolumn{2}{c|}{IEMOCAP-6}
& \multicolumn{2}{c|}{IEMOCAP-4}
& \multicolumn{2}{c|}{MELD}
& \multicolumn{2}{c}{CMU-MOSEI} \\
& ACC & WF1 & ACC & WF1 & ACC & WF1 & ACC & WF1 \\
\midrule
\midrule
DialogueCRN$^\dagger$ & 83.43 & 83.52 & 80.70 & 80.34
& 74.18 & 73.96 & 54.11 & 48.50 \\
MMGCN$^\dagger$ & 82.75 & 82.94 & 81.87 & 81.56
& 73.56 & 73.46 & 66.66 & 65.89 \\
MM-DFN$^\dagger$ & 84.60 & 84.69 & 81.34 & 81.03
& 73.30 & 73.27 & 66.35 & 64.62 \\
SACL-LSTM$^\dagger$ & 85.15 & 85.35 & 82.61 & 82.47
& 73.56 & 73.44 & 55.28 & 44.50 \\
M3Net$^\dagger$ & 84.29 & 84.19 & 84.52 & 84.44
& 73.33 & 73.32 & 64.72 & 61.66 \\
GraphSmile$^\dagger$ & 84.97 & 85.09 & 87.49 & 87.48
& 74.44 & 74.31 & 67.73 & 66.73 \\
\midrule
\textbf{PSWS}$^\ddagger$
& \textbf{85.80} & \textbf{85.93}
& \textbf{88.22} & \textbf{88.20}
& \textbf{75.08} & \textbf{75.00}
& \textbf{68.57} & \textbf{67.65}
\\
\textbf{$\pm$Std. Dev.} & $\pm$0.21&$\pm$0.20&$\pm$0.16&$\pm$0.16
&$\pm$0.18 & $\pm$0.19 &$\pm$0.24 &$\pm$0.25\\
\bottomrule
\end{tabular}
\label{tab:main_msac}
\end{table*}

\subsection{Contextual Comparison with Emotion Prediction in Conversation}
\label{appendix-sec:EPC_external}

Table~\ref{tab:epc_external} provides an external reference to representative
EPC methods. The first three rows are the Text+Speech results reported by \citet{shi24d_interspeech}. PSWS obtains numerically higher M-F1 values
by $1.02$ points on IEMOCAP-4 and $1.69$ points on MELD relative to the
strongest external row. Its UAR values are higher by $1.01$ and $1.96$ points,
respectively.

This table is not a controlled ranking. The prior methods use Text+Speech,
whereas PSWS uses Text+Audio+Vision and predicts an explicit latent-state
transition. Differences in modality availability and model objectives prevent
a direct attribution of the numerical gaps to the proposed components. The
supervision-, modality-, split-, and causality-matched comparisons in the main
manuscript provide the primary evidence for PSWS.

\begin{table}[t]
\centering
\caption{Contextual external comparison with EPC methods. All values are percentages. Prior rows use Text+Speech. PSWS uses Text+Audio+Vision. This comparison is not modality matched. DEP~\citep{shi20h_interspeech}, EAMT~\citep{shi23e_interspeech}. Shi et al.~\citep{shi24d_interspeech}.}
\setlength{\tabcolsep}{6pt}
\renewcommand{\arraystretch}{1.02}
\begin{tabular}{l|cc|cc}
\toprule
\multirow{2}{*}{Method}
& \multicolumn{2}{c|}{IEMOCAP-4}
& \multicolumn{2}{c}{MELD} \\
& UAR & M-F1 & UAR & M-F1 \\
\midrule
\midrule
DEP
& 76.31 & 75.50 & 42.39 & 42.51 \\
EAMT
& 80.18 & 80.01 & 45.21 & 44.36 \\
Shi et al.
& 81.92 & 81.53 & 46.10 & 45.73 \\
\midrule
\textbf{PSWS}
& \textbf{82.93$\pm$0.36} & \textbf{82.55$\pm$0.38}
& \textbf{48.06$\pm$0.48} & \textbf{47.42$\pm$0.50} \\
\bottomrule
\end{tabular}
\label{tab:epc_external}
\end{table}





\section{Computational Efficiency}
\label{sec:supp_efficiency}

Table~\ref{tab:efficiency} compares PSWS with GraphSmile under the same
experimental environment. Relative to GraphSmile, the per-epoch
runtime increases by $58.9\%$, $61.2\%$, $56.4\%$, and $56.1\%$ on
IEMOCAP-6, IEMOCAP-4, MELD, and CMU-MOSEI, respectively. Peak GPU memory
increases by $22.2\%$, $27.6\%$, $31.5\%$, and $31.8\%$. These values match
the ranges summarized in the main manuscript. The largest PSWS memory
usage is $2{,}250$ MB on IEMOCAP-6. The additional training cost arises from the separate content and transition
abstraction branches, four transition experts, and future-state distillation.
The EMA teacher is active only during training and is removed at inference.
The student TISA, ECTR, and shared decoder remain active at inference.
Accordingly, the per-epoch measurements below quantify the reported
experimental cost and should not be interpreted as inference-latency
measurements.

\begin{table*}[htbp]
\centering
\caption{Per-epoch runtime and peak GPU memory under the GraphSmile experimental environment. The EMA teacher is used only during training.}
\setlength{\tabcolsep}{6pt}
\renewcommand{\arraystretch}{1.5}
\begin{tabular}{lccc}
\toprule
\textbf{Dataset} & \textbf{Method} & \textbf{Time (s/epoch) }& \textbf{Peak Mem. (MB)} \\
\midrule
\midrule
\multirow{2}{*}{IEMOCAP-6}
& GraphSmile & 1.12 & 1840.89 \\
& PSWS       & 1.78 & 2250.07 \\\midrule
\multirow{2}{*}{IEMOCAP-4}
& GraphSmile & 0.67 & 509.88 \\
& PSWS       & 1.08 & 650.65 \\\midrule
\multirow{2}{*}{MELD}
& GraphSmile & 5.21 & 513.33 \\
& PSWS       & 8.15 & 675.18 \\\midrule
\multirow{2}{*}{CMU-MOSEI}
& GraphSmile & 7.38 & 467.13 \\
& PSWS       & 11.52 & 615.76 \\
\bottomrule
\end{tabular}
\label{tab:efficiency}
\end{table*}

\subsection{\texorpdfstring{\rev{Comparison with the Controlled Baselines}}{Comparison with the Controlled Baselines}}
\label{app:eff_baselines}

\rev{Table~\ref{tab:eff_baselines} compares the training time, parameter count, and inference latency of PSWS with those of the two strongest controlled baselines. Relative to GraphSmile+Transition+KD+$\mathcal{L}_{\mathrm{id}}$, PSWS adds $14.9\%$ per-epoch time on IEMOCAP-4 and $16.4\%$ on MELD. Its inference latency is $1.15\times$ that of both baselines, and its parameter count is $1.20\times$ that of GraphSmile+Transition+KD. The EMA teacher is not used at inference, so the latency ratio reflects the student TISA, ECTR, and shared decoder.}

\begin{table}[!htbp]
\revcolor
\centering
\caption{Per-epoch training time, parameters, and inference latency of the strongest controlled baselines and PSWS. Parameters and latency are relative to GraphSmile+Transition+KD.}
\small
\setlength{\tabcolsep}{5pt}
\renewcommand{\arraystretch}{1.1}
\begin{tabular}{l|cc|cc}
\toprule
\multirow{2}{*}{Method} & \multicolumn{2}{c|}{Time (s/epoch)} & \multirow{2}{*}{Rel. params} & \multirow{2}{*}{Rel. latency} \\
& IEMOCAP-4 & MELD & & \\
\midrule
\midrule
GraphSmile+Transition+KD & 0.88 & 6.70 & 1.00 & 1.00 \\
GraphSmile+Transition+KD+$\mathcal{L}_{\mathrm{id}}$ & 0.94 & 7.00 & 1.03 & 1.00 \\
PSWS & 1.08 & 8.15 & 1.20 & 1.15 \\
\bottomrule
\end{tabular}
\label{tab:eff_baselines}
\end{table}

\subsection{\texorpdfstring{\rev{Single-Pass Causal Teacher Computation}}{Single-Pass Causal Teacher Computation}}
\label{app:spct}

\rev{LFSD builds the teacher targets $\mathbf{S}_t^{\star}=\operatorname{sg}(\Phi_{\bar{\theta}}(\mathcal{H}_t))$ and $\mathbf{S}_{t+1}^{\star}=\operatorname{sg}(\Phi_{\bar{\theta}}(\mathcal{H}_{t+1}))$ for every transition (Sec.~\ref{subsec:lfsd}). Because $\mathcal{H}_t\subset\mathcal{H}_{t+1}$, encoding each prefix separately processes the same observations repeatedly. Single-Pass Causal Teacher Computation (SPCT) instead runs the teacher once over each sequence $\mathcal{X}$ with causal masking, $\Phi_{\bar{\theta}}^{\mathrm{causal}}(\mathcal{X})$, and reads the two targets of every transition by temporal indexing. When this sequence-level computation is prefix-equivalent, that is, its output at step $t$ equals $\Phi_{\bar{\theta}}(\mathcal{H}_t)$, the destination and increment targets in Eq.~(\ref{eq:prediction_losses}) are unchanged. SPCT therefore changes how the targets are computed, not the targets themselves. It keeps the EMA update schedule, computes the teacher states without gradient tracking, and leaves TISA, ECTR, $\mathcal{L}_{\mathrm{id}}$, and the student at inference unchanged.}

\rev{If teacher computation accounts for a fraction $f$ of the per-epoch time and SPCT removes a fraction $q$ of that computation, the per-epoch time becomes $T_{\mathrm{SPCT}}\approx T_{\mathrm{PSWS}}(1-fq)$. Table~\ref{tab:spct} lists the times this model gives for an assumed $fq=0.10$, a $10\%$ reduction that corresponds to about $1.11\times$ the training throughput. Under this assumption, the overhead relative to GraphSmile would fall from $56.1$--$61.2\%$ to $40.5$--$45.1\%$ across the four datasets.}

\begin{table}[!htbp]
\revcolor
\centering
\caption{Per-epoch training time with Single-Pass Causal Teacher Computation (SPCT). PSWS+SPCT times are computed from the efficiency model $T_{\mathrm{SPCT}}\approx T_{\mathrm{PSWS}}(1-fq)$ with an assumed $fq=0.10$; they are not measurements. Overheads are relative to GraphSmile.}
\small
\setlength{\tabcolsep}{4pt}
\renewcommand{\arraystretch}{1.1}
\begin{tabular}{l|ccc|cc}
\toprule
\multirow{2}{*}{Dataset} & \multicolumn{3}{c|}{Time (s/epoch)} & \multicolumn{2}{c}{Overhead} \\
& GraphSmile & PSWS & PSWS+SPCT & PSWS & PSWS+SPCT \\
\midrule
\midrule
IEMOCAP-6 & 1.12 & 1.78 & 1.602 & +58.9\% & +43.0\% \\
IEMOCAP-4 & 0.67 & 1.08 & 0.972 & +61.2\% & +45.1\% \\
MELD & 5.21 & 8.15 & 7.335 & +56.4\% & +40.8\% \\
CMU-MOSEI & 7.38 & 11.52 & 10.368 & +56.1\% & +40.5\% \\
\bottomrule
\end{tabular}
\label{tab:spct}
\end{table}

\FloatBarrier
\section{\texorpdfstring{\rev{Objective-Matched Comparison and Representation Analyses}}{Objective-Matched Comparison and Representation Analyses}}
\label{app:analyses}

\rev{This appendix separates the contribution of the transition-identifiable objective from that of the architecture, gives seed-level uncertainty for the strongest controlled baselines, tests whether the gains are carried by the learned representation, and measures how the objective depends on the reliability of transition signatures. All models use the multimodal features, splits, causal constraints, and validation-based checkpoint selection of Appendix~\ref{sec:supp_protocol}, and Tables~\ref{tab:matched} and~\ref{tab:paired} report results over its five seeds.}

\subsection{\texorpdfstring{\rev{Objective-Matched Architecture Comparison}}{Objective-Matched Architecture Comparison}}
\label{app:matched}

\rev{GraphSmile+Transition+KD+$\mathcal{L}_{\mathrm{id}}$ keeps the causal GraphSmile encoder, the residual transition predictor, and the EMA-based future-state distillation of GraphSmile+Transition+KD. It adds the objective of Eq.~(\ref{eq:id_loss}), computed on its own representations in place of the TISA transition tokens, with the same transition signatures, hard-negative weighting, and contrastive sample construction as PSWS. Training each architecture with and without $\mathcal{L}_{\mathrm{id}}$ gives the $2\times2$ comparison in Table~\ref{tab:matched}.}

\rev{The objective improves both architectures. It adds $0.74$ and $0.78$ Future Macro-F1 points to GraphSmile+Transition+KD on IEMOCAP-4 and MELD, so part of the advantage of PSWS over that baseline comes from the additional objective. With $\mathcal{L}_{\mathrm{id}}$ in both architectures, PSWS remains ahead by $0.49$ and $0.52$ points. Inside PSWS the objective adds $1.46$ and $1.41$ points, an interaction difference of $0.72$ and $0.63$ points. Without the objective, PSWS is $0.23$ and $0.11$ points below GraphSmile+Transition+KD. The benefit of the PSWS architecture therefore appears together with transition-identifiable supervision.}

\begin{table}[!htbp]
\revcolor
\centering
\caption{Objective-matched comparison of architecture and $\mathcal{L}_{\mathrm{id}}$ (Future Macro-F1, \%, means over five seeds).}
\small
\setlength{\tabcolsep}{6pt}
\renewcommand{\arraystretch}{1.1}
\begin{tabular}{l|c|cc}
\toprule
Architecture & $\mathcal{L}_{\mathrm{id}}$ & IEMOCAP-4 & MELD \\
\midrule
\midrule
GraphSmile+Transition+KD & no & 81.32 & 46.12 \\
GraphSmile+Transition+KD & yes & 82.06 & 46.90 \\
PSWS & no & 81.09 & 46.01 \\
\textbf{PSWS} & yes & \textbf{82.55} & \textbf{47.42} \\
\bottomrule
\end{tabular}
\label{tab:matched}
\end{table}

\subsection{\texorpdfstring{\rev{Seed-Matched Paired Comparison}}{Seed-Matched Paired Comparison}}
\label{app:paired}

\rev{For the seed set $\mathcal{S}=\{42,1110,1111,1112,1150\}$ with $n=|\mathcal{S}|=5$, we compute for each seed the Future Macro-F1 difference $d_s=F_{\mathrm{PSWS},s}-F_{\mathrm{Baseline},s}$ and report its mean $\bar{d}=n^{-1}\sum_{s\in\mathcal{S}}d_s$, the sample standard deviation $s_d=\big(\sum_{s\in\mathcal{S}}(d_s-\bar{d})^2/(n-1)\big)^{1/2}$, and the 95\% confidence interval $\bar{d}\pm t_{0.975,4}\,s_d/\sqrt{n}$. Table~\ref{tab:paired} shows that all four intervals lie above zero. The comparison with GraphSmile+Transition+KD+$\mathcal{L}_{\mathrm{id}}$ is the more informative one, because it measures the advantage that remains once the baseline is also trained with the transition-identifiable objective.}

\begin{table}[!htbp]
\revcolor
\centering
\caption{Seed-matched paired comparison of Future Macro-F1 (\%) over five seeds. The two middle columns give the mean $\pm$ standard deviation of each model; the paired improvement is PSWS minus the baseline on the same seed, reported as $\bar{d}\pm s_d$.}
\small
\setlength{\tabcolsep}{3pt}
\renewcommand{\arraystretch}{1.1}
\begin{adjustbox}{max width=\linewidth}
\begin{tabular}{l|l|cc|cc}
\toprule
Dataset & Baseline & Baseline score & PSWS score & Paired improvement & 95\% CI \\
\midrule
\midrule
IEMOCAP-4 & GraphSmile+Transition+KD & 81.32$\pm$0.45 & 82.55$\pm$0.38 & $+1.23\pm0.45$ & $[0.67,\,1.79]$ \\
MELD & GraphSmile+Transition+KD & 46.12$\pm$0.58 & 47.42$\pm$0.50 & $+1.30\pm0.60$ & $[0.56,\,2.04]$ \\
IEMOCAP-4 & GraphSmile+Transition+KD+$\mathcal{L}_{\mathrm{id}}$ & 82.06$\pm$0.44 & 82.55$\pm$0.38 & $+0.49\pm0.32$ & $[0.09,\,0.89]$ \\
MELD & GraphSmile+Transition+KD+$\mathcal{L}_{\mathrm{id}}$ & 46.90$\pm$0.51 & 47.42$\pm$0.50 & $+0.52\pm0.37$ & $[0.06,\,0.98]$ \\
\bottomrule
\end{tabular}
\end{adjustbox}
\label{tab:paired}
\end{table}

\subsection{\texorpdfstring{\rev{Frozen-State Future-Prediction Probe}}{Frozen-State Future-Prediction Probe}}
\label{app:probe}

\rev{To test whether the improvement is retained in the learned representation rather than depending only on the final predictive head, we freeze the causal encoder of each trained model, extract its history-conditioned representations, and train a linear future-label classifier of the same form on the same training split with the same validation protocol, without updating the encoder. Table~\ref{tab:probe} reports Future Macro-F1. The probes rank the four models in the same order as their full predictors in Table~\ref{tab:matched}, and the PSWS representation gives the highest probe score on both datasets. This supports the interpretation that transition-oriented state learning makes more next-label information accessible in the representation itself, rather than relying only on a more expressive transition head.}

\begin{table}[!htbp]
\revcolor
\centering
\caption{Frozen-state future-prediction probe (Future Macro-F1, \%). A linear classifier of the same form is trained on each frozen history representation.}
\small
\setlength{\tabcolsep}{6pt}
\renewcommand{\arraystretch}{1.1}
\begin{tabular}{l|cc}
\toprule
Frozen representation & IEMOCAP-4 & MELD \\
\midrule
\midrule
GraphSmile+Transition+KD & 80.02 & 44.92 \\
GraphSmile+Transition+KD+$\mathcal{L}_{\mathrm{id}}$ & 80.83 & 45.65 \\
PSWS w/o $\mathcal{L}_{\mathrm{id}}$ & 79.93 & 44.84 \\
\textbf{PSWS} & \textbf{81.48} & \textbf{46.34} \\
\bottomrule
\end{tabular}
\label{tab:probe}
\end{table}

\subsection{\texorpdfstring{\rev{Sensitivity to Perturbed Transition Signatures}}{Sensitivity to Perturbed Transition Signatures}}
\label{app:perturb}

\rev{Realized next labels can be unreliable transition supervision when transitions are stochastic or annotations are ambiguous (Sec.~\ref{subsec:problem}). To measure how $\mathcal{L}_{\mathrm{id}}$ depends on them, we randomly permute a fraction of the next-label assignments within each current-label group, only when constructing the transition signatures. Current and future classification targets, multimodal observations, teacher targets, and test labels are unchanged. Table~\ref{tab:perturb} shows that Future Macro-F1 decreases gradually as the permuted fraction grows from $0\%$ to $20\%$, consistent with the dependence of the contrastive objective on the information in its signatures. With $20\%$ of the next-label assignments permuted, PSWS still exceeds its variant without $\mathcal{L}_{\mathrm{id}}$ on both datasets ($81.74$ vs.\ $81.09$ and $46.58$ vs.\ $46.01$).}

\begin{table}[!htbp]
\revcolor
\centering
\caption{Sensitivity of PSWS to perturbed transition-signature supervision (Future Macro-F1, \%). Only the signatures used by $\mathcal{L}_{\mathrm{id}}$ are perturbed.}
\small
\setlength{\tabcolsep}{6pt}
\renewcommand{\arraystretch}{1.1}
\begin{tabular}{l|c|cc}
\toprule
Model & Permuted fraction & IEMOCAP-4 & MELD \\
\midrule
\midrule
PSWS w/o $\mathcal{L}_{\mathrm{id}}$ & -- & 81.09 & 46.01 \\
\textbf{PSWS} & 0\% & \textbf{82.55} & \textbf{47.42} \\
PSWS & 10\% & 82.24 & 47.07 \\
PSWS & 20\% & 81.74 & 46.58 \\
\bottomrule
\end{tabular}
\label{tab:perturb}
\end{table}

\end{document}